\documentclass[aps,prl,reprint,superscriptaddress]{revtex4-2}

\usepackage{amsmath,amssymb,bm}

\usepackage{graphicx}

\usepackage{physics}

\usepackage{tikz}
\usepackage{xcolor}

\usepackage{mathtools}
\usepackage[hidelinks]{hyperref}

\begin{document}

\title{Quantum Kovacs Effect and the Role of Bath-Induced Coherence}

\author{Jonas Lampp}

\affiliation{Physikalisches Institut, Albert-Ludwigs-Universit\"at Freiburg, Hermann-Herder-Stra\ss e 3, D-79104 Freiburg, Germany}

\author{Franklin L. S. Rodrigues}

\affiliation{Physikalisches Institut, Albert-Ludwigs-Universit\"at Freiburg, Hermann-Herder-Stra\ss e 3, D-79104 Freiburg, Germany}

\affiliation{EUCOR Centre for Quantum Science and Quantum Computing, Albert-Ludwigs-Universit\"at Freiburg, Hermann-Herder-Stra\ss e 3, D-79104 Freiburg, Germany}

\author{Heinz-Peter Breuer}

\affiliation{Physikalisches Institut, Albert-Ludwigs-Universit\"at Freiburg, Hermann-Herder-Stra\ss e 3, D-79104 Freiburg, Germany}

\affiliation{EUCOR Centre for Quantum Science and Quantum Computing, Albert-Ludwigs-Universit\"at Freiburg, Hermann-Herder-Stra\ss e 3, D-79104 Freiburg, Germany}

\begin{abstract}
The Kovacs effect is a memory effect in which a dynamical observable temporarily departs from its equilibrium value even though it has already reached this value before. We demonstrate a quantum-coherent mechanism for this effect in a three-level $\Lambda$ system coupled to a thermal reservoir. Following a two-step temperature quench, no appreciable Kovacs response is found in the mean energy for independent dissipative channels in the nearly degenerate regime. In contrast, correlations between these channels generate coherence between the lower states, which feeds back into the populations, leading to a characteristic Kovacs hump in the energy response. Our results suggest the possibility of using the Kovacs effect as a spectroscopic probe of bath-induced coherences.

\end{abstract}

\maketitle

\textit{Introduction.—}
The equilibration of certain system observables does not necessarily erase the information about their previous evolution. A paradigmatic example is the Kovacs effect~\cite{Kovacs1963}. In the standard protocol, a system initially at thermal equilibrium is quenched to a lower temperature and allowed to relax.
At a waiting time $t_{\rm w}$, the bath temperature is changed to an intermediate value at which a macroscopic observable already matches its equilibrium value. Nevertheless, the observable may subsequently depart from this value, developing a hump before returning to equilibrium.
The Kovacs effect therefore shows that the value of a single thermodynamic observable is, in general, insufficient to specify the nonequilibrium state~\cite{PradosBrey2010,BouchbinderLanger2010}.

Initially introduced in the context of glassy polymers, the Kovacs effect is now understood as a more general manifestation of nonequilibrium relaxation~\cite{PradosBrey2010,PeyrardGarden2020,Teza2026}. It has been studied in a broad range of classical nonequilibrium systems and observed in the thermalization of an optically levitated nanoparticle~\cite{Militaru2021}. A central ingredient is the coexistence of different relaxation modes. In particular, a three-state classical model can already display a Kovacs response, showing that neither a macroscopic number of degrees of freedom nor a complicated energy landscape is required for the effect~\cite{PeyrardGarden2020}. Recently, a general study on the description by means of classical generalized Langevin equations has been reported \cite{Degro2026}.

The Kovacs protocol has also been extended to quantum many-body disordered systems~\cite{CugliandoloLozanoLozza2004}. However, there the memory effect persists already in the classical limit.
The role of quantum-coherent relaxation mechanisms thus remains to be clarified.
Open quantum systems \cite{BreuerPetruccione2002} provide a natural setting to address this question: when distinct system transitions are coupled to the same reservoir, the corresponding dissipative channels can interfere, generating coherence between energy levels and modifying the population dynamics \cite{Koyu2022}.
This raises the question: can the bath-induced coupling between populations and quantum coherences give rise to a pronounced Kovacs response, which is negligible in the
corresponding classical dynamics?

\begin{figure}[t]
  \centering
  \scalebox{0.9}{%
    \begin{tikzpicture}[
      >=stealth,
      level/.style={line width=1pt},
      gap/.style={latex-latex, thin},
      bath/.style={rounded corners, draw, align=center, inner sep=4pt},
      every node/.style={font=\small}
      ]
      \draw[level] (-2.3,0.00) -- (-0.7,0.00);
      \draw[level] ( 0.7,0.35) -- ( 2.3,0.35);
      \draw[level] (-1.0,4.0) -- (1.0,4.0);
      \node[left]  at (-2.3,0.00) {$|0\rangle$};
      \node[right] at ( 2.3,0.35) {$|1\rangle$};
      \node[right] at ( 1.0,4.0) {$|2\rangle$};
      \draw[gap] (0.15,0.00) -- (0.15,0.35)
          node[midway,right] {$\delta$};
      \draw[<->, thick] (-0.3,3.85) -- (-1.5,0.15)
        node[midway,left] {$\omega_0$};
      \draw[<->, thick] ( 0.3,3.85) -- ( 1.5,0.50)
        node[midway,right] {$\omega_1$};
      \end{tikzpicture}
    }
  \caption{
  Three-level $\Lambda$ system.
  The excited state $\ket{2}$ is coupled to two nearly degenerate ground states
  $\ket{0}$ and $\ket{1}$ with transition frequencies $\omega_0$
  and $\omega_1$, respectively, and energy gap $\delta$.
  The system interacts with a reservoir in thermal equilibrium.
  }
  \label{fig:model}
  \end{figure}
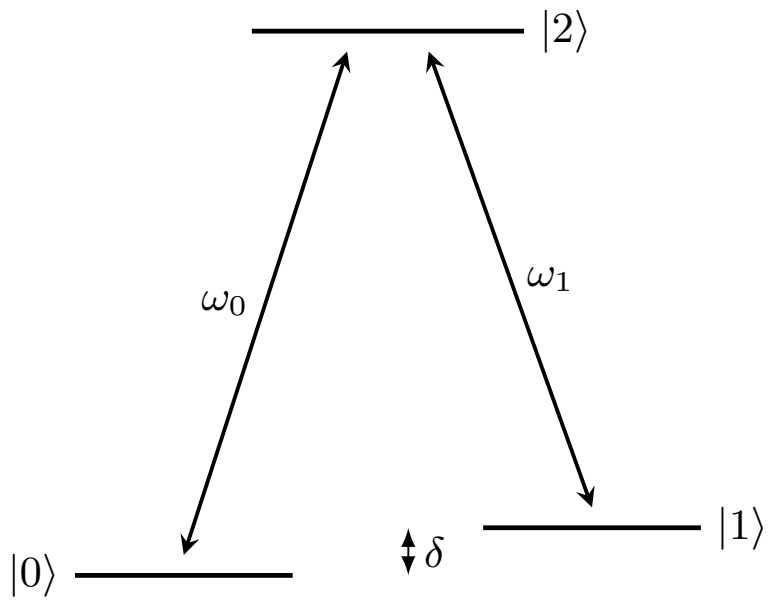

In this Letter, we find a positive answer to this question using a three-level $\Lambda$ system \cite{ScullyZubairy1997} coupled to a thermal bosonic reservoir sketched in Fig.~\ref{fig:model}. The excited state is connected to two lower states through two transitions induced by the same bath. Their degree of coherence is controlled by a correlation parameter $\kappa$. When $\kappa = 0$, bath-induced interference vanishes and the population dynamics reduces to a classical Pauli master equation \cite{Kampen1992}. For finite $\kappa$, the common bath can generate coherence between the lower states.
We show that, in the nearly degenerate regime investigated here, the Kovacs response is negligible for $\kappa=0$ but becomes pronounced for finite $\kappa$. The effect is thus associated with a dynamical degree of freedom absent from the corresponding classical population dynamics.

\textit{Model.—}
We consider a three-level $\Lambda$ system $S$ weakly coupled to a thermal bosonic reservoir $B$. Throughout, we set $\hbar=k_{\rm B}=1$. The system contains two lower states, $\ket{0}$ and $\ket{1}$, with energies $0$ and $\delta \geq 0$, and one excited state $\ket{2}$ with energy $\epsilon$. The total system Hamiltonian is given by
$H_{\rm tot} = H_S + H_B + H_I$, where
\begin{equation}
  H_S= \delta\ketbra{1}{1} + \epsilon \ketbra{2}{2}
\label{eq:HS}
\end{equation}
is the system Hamiltonian. The reservoir is modeled as a continuum of bosonic modes,
\begin{equation}
H_B=\sum_{\mu}\int_0^\infty d\nu\,
\nu\,b_\mu^\dagger(\nu)b_\mu(\nu),
\label{eq:HB}
\end{equation}
where $\nu$ is the bath-mode frequency, $\mu$ labels independent reservoir channels at fixed frequency (for example, polarization channels), and $b_\mu(\nu)$ and $b_\mu^\dagger(\nu)$ are the annihilation and creation operators of a boson in channel $\mu$ with frequency $\nu$. These operators satisfy the usual bosonic commutation relations $\left[b_\mu(\nu),b_{\mu'}^\dagger(\nu')\right] = \delta_{\mu\mu'}\delta(\nu-\nu')$. The two dipole-allowed transitions $\ket{2} \leftrightarrow \ket{0}$ and $\ket{2}\leftrightarrow \ket{1}$ couple to the same reservoir.

We write the interaction Hamiltonian in the rotating-wave approximation as
\begin{equation}
  H_I = \sum_{\alpha=0,1} \left( A_\alpha^{(-)}\otimes B_\alpha^{(+)} + A_\alpha^{(+)}\otimes B_\alpha^{(-)} \right),
\label{eq:HI}
\end{equation}
where the index $\alpha\in\{0,1\}$ labels the two system transitions. The system raising operators are
\begin{equation}
  A_0^{(+)} = \ketbra{2}{0}, \qquad A_1^{(+)} = \ketbra{2}{1},
\label{eq:Asystem}
\end{equation}
and $A_\alpha^{(-)} = (A_\alpha^{(+)})^\dagger$ are the corresponding lowering operators. The bath operators associated with transition $\alpha$ are
\begin{equation}
  B_\alpha^{(+)} = \sum_\mu\int_0^\infty d\nu \, g_{\alpha\mu}(\nu)b_\mu^\dagger(\nu),
\label{eq:Bbath}
\end{equation}
where $g_{\alpha\mu}(\nu)$ is the coupling amplitude between transition $\alpha$ and reservoir channel $\mu$ at frequency $\nu$, and again $B_\alpha^{(-)} = (B_\alpha^{(+)})^\dagger$.
The transition Bohr frequencies are $\omega_0 = \epsilon$ and $\omega_1 = \epsilon -\delta$,
while we are mainly concerned with the nearly degenerate regime, viz. $\delta \ll \epsilon$.
The reservoir is initially in the thermal Gibbs state
$\rho_B = e^{-\beta H_B}/Z_B$,
where $\beta=1/T$ is the inverse of the bath temperature $T$ and $Z_B$ is the reservoir partition function.

The correlations between the two dissipative channels are encoded in the spectral density tensor
\begin{equation}
J_{\alpha\beta}(\nu) = \sum_\mu g_{\alpha\mu}(\nu)g_{\beta\mu}^*(\nu),
\qquad \alpha,\beta\in\{0,1\},
\label{eq:Jab}
\end{equation}
where $J_{00}$ and $J_{11}$ describe the individual transition coupling densities, while $J_{01}=J_{10}^*$ describes their bath-induced cross correlation. Following the parametrization used below, we define
\begin{equation}
\kappa(\nu)
:=\,
\frac{\lvert J_{01}(\nu) \lvert}
{\sqrt{J_{00}(\nu)J_{11}(\nu)}},
\label{eq:kappa}
\end{equation}
satisfying $0 \leq \kappa(\nu) \leq 1$ due to the Cauchy--Schwarz inequality.
The parameter $\kappa$ therefore quantifies the overlap of the two system--bath couplings: $\kappa=0$ corresponds to mutually orthogonal couplings and vanishing interference, whereas $\kappa=1$ corresponds to maximal overlap.
Closely related vacuum-induced interference has been studied in multilevel atomic systems, including $V$-type configurations with cross-damping between decay channels~\cite{CalderonAntonCarreno2003} and $\Lambda$ systems in which spontaneous emission generates coherence between the lower states~\cite{MenonAgarwal1998}.
Ground state coherence generated by spontaneous radiative decay has also been observed in charged GaAs quantum dots~\cite{Dutt2005}.
A microscopic realization of the correlation parameter $\kappa$ in terms of transition dipole moments for a $\Lambda$ system coupled to the quantized radiation field is discussed in \hyperref[sm:radiation]{Sec.~\ref*{sm:radiation} of the Supplemental Material}. In the calculations below we take $\kappa(\nu)\equiv\kappa$ to be frequency independent and assume an ohmic spectral density tensor
\begin{equation}
    J_{\alpha\beta}(\nu)
    \equiv \alpha \nu
    \exp\left(-\frac{\nu}{\omega_c}\right)\eta_{\alpha\beta}, \quad \eta =\begin{pmatrix}
    1 & \kappa \\
    \kappa & 1
    \end{pmatrix}
\end{equation}
with cutoff frequency $\omega_c$ and coupling strength $\alpha$.

\begin{figure*}[!t]
\centering
\includegraphics[width=\textwidth]{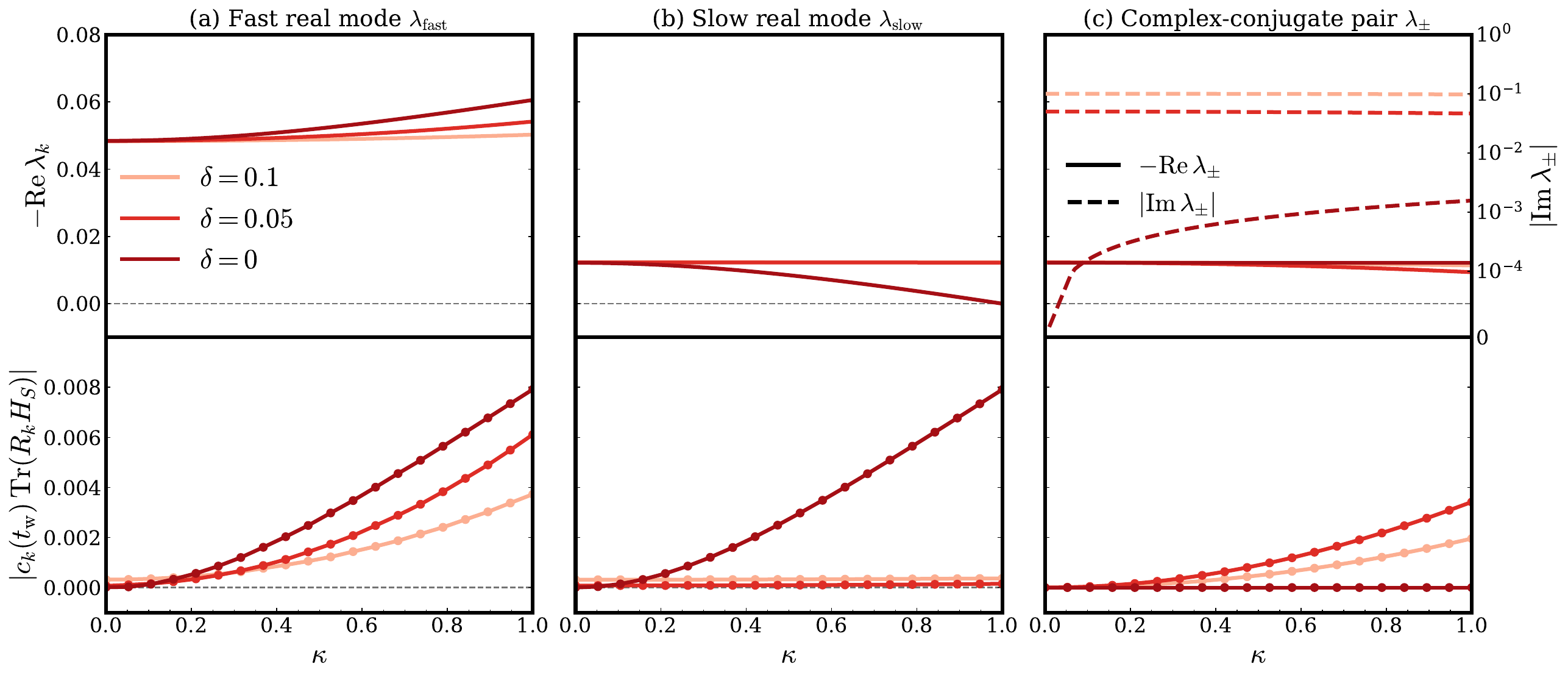}
\caption{Eigenvalues $\lambda_k$ (upper panels) and the magnitudes of the weights $|c_k(t_{\rm w}) \Tr\!\left[H_SR_k\right]|$ (lower panels) of each relaxation mode for the Kovacs hump (see Eq.~\eqref{EQ:ENERGYDEVIATION}) as functions of $\kappa$, for $\delta=0,0.05,0.1$. Panels (a) and (b) show the fast and slow real modes $\lambda_\mathrm{fast}$ and $\lambda_\mathrm{slow}$, respectively. Panel (c) shows the complex-conjugate pair, with the negative real part (solid lines, left axis) and the magnitude of the imaginary part (dashed lines, right axis).
The temperatures of the three stages are $T_h=5$, $T_c=1$, and $T=2.5$, with $\epsilon = 1$, a system--bath coupling strength $\alpha=10^{-3}$ and cutoff frequency $\omega_c = 20$.
}
\label{fig:spectrum}
\end{figure*}

\textit{Redfield master equation.—} We work in the weak-coupling and Born--Markov regime and do not perform the secular approximation between the two nearly degenerate transitions. The resulting Redfield master equation for the open system density
matrix $\rho_S(t)$ in the Schrödinger picture reads~\cite{Redfield1957,BreuerPetruccione2002}
\begin{equation}
    \begin{aligned}
        \dot{\rho}_{S} =& \mathcal{L}_T[\rho_S]\\
        =& -i \left[H_S, \rho_{S} \right]\\
        &+ \sum_{\alpha,\beta}\Gamma_{\alpha\beta}^{(-)}(\omega_\beta)\,
        \Bigl( A_{\beta}^{(-)} \rho_{S} A_{\alpha}^{(+)} - A_{\alpha}^{(+)} A_{\beta}^{(-)} \rho_{S} \Bigr)
        \\
        &+ \sum_{\alpha,\beta} \Gamma_{\alpha\beta}^{(+)}(\omega_\beta)
        \Bigl( A_{\beta}^{(+)} \rho_{S} A_{\alpha}^{(-)} - A_{\alpha}^{(-)} A_{\beta}^{(+)} \rho_{S} \Bigr)
        \\
        &+ \sum_{\alpha,\beta} \Omega_{\alpha\beta}^{(-)}(\omega_\alpha)
        \Bigl( A_{\beta}^{(-)} \rho_{S} A_{\alpha}^{(+)} - \rho_{S}A_{\alpha}^{(+)} A_{\beta}^{(-)} \Bigr)
        \\
        &+ \sum_{\alpha,\beta} \Omega_{\alpha\beta}^{(+)}(\omega_\alpha)
        \Bigl( A_{\beta}^{(+)} \rho_{S} A_{\alpha}^{(-)} - \rho_{S}A_{\alpha}^{(-)} A_{\beta}^{(+)} \Bigr),
    \end{aligned}
    \label{eq:redfield}
\end{equation}
where $\mathcal{L}_T$ denotes the generator of the master equation at temperature $T$. The coefficients entering the generator are related by $\Omega_{\alpha\beta}^{(\pm)}(\omega)=\Gamma_{\beta\alpha}^{(\pm)*}(\omega)$, where
\begin{equation}
    \Gamma_{\alpha\beta}^{(\pm)}(\omega_\beta) = \int_0^\infty ds\, e^{\mp i\omega_\beta s}
    \left\langle B_\alpha^{(\pm)}(s)B_\beta^{(\mp)}(0) \right\rangle
    \label{eq:Gamma}
\end{equation}
are the one-sided Fourier transforms of the bath correlation functions
(for details of the derivation of Eq.~\eqref{eq:redfield}, see \hyperref[sm:master]{Sec.~\ref*{sm:master} of the Supplemental Material}).

As the full Redfield equation does not generally guarantee positivity \cite{BreuerPetruccione2002}, we have checked that for finite detuning, $\delta>0$, the density matrix is always positive in all our simulations. Moreover, we emphasize that the stationary state of the master equation \eqref{eq:redfield}, denoted by $\rho_{\rm SS}(T)$ in the following, is generally not equal to the Gibbs state. %

\textit{Kovacs protocol.—} We monitor the system energy
\begin{equation}
    E(t)=\Tr\!\left[H_S\rho_S(t)\right].
\label{eq:energy}
\end{equation}
The system is initially prepared in the stationary state $\rho_{\rm SS}(T_h)$ corresponding to a bath temperature $T_h$. At time $t=0$, the reservoir temperature is quenched to $T_c<T_h$ and the state evolves with the corresponding generator $\mathcal{L}_{T_c}$. We then choose a final temperature $T$ satisfying $T_c<T<T_h$ and determine the waiting time $t_{\rm w}$ from the matching condition
\begin{equation}
    E(t_{\rm w}) \equiv
    \Tr\!\left[H_S\rho_S(t_{\rm w})\right] = \Tr\!\left[H_S\rho_{\rm SS}(T)\right] \equiv E_{\rm SS}(T).
\label{eq:matching}
\end{equation}
At $t=t_{\rm w}$, the bath temperature is instantaneously changed from $T_c$ to $T$.
A Kovacs response is observed when the energy subsequently departs from $E_{\rm SS}(T)$ before eventually relaxing back to it.
The matching condition in Eq.~\eqref{eq:matching} fixes only the energy and not the full density matrix.
This can be seen directly from the eigenmode decomposition of the generator after the second temperature switch.
Let $R_k$ and $L_k$ denote its right and left eigenoperators \cite{Minganti2018},
\begin{equation} \label{eigenvalues}
    \mathcal{L}_{T}R_k=\lambda_k R_k,
    \qquad
    \mathcal{L}_{T}^{\dagger}L_k=\lambda_k^*L_k,
\end{equation}
assuming a complete set of eigenoperators, chosen biorthogonal such that $\Tr [ L_k^\dagger R_l ]=\delta_{kl}$.
The stationary mode is $R_0=\rho_{\rm SS}(T)$ with $\lambda_0=0$. Defining $\tau=t-t_{\rm w}$, the post-matching state is given by (see \hyperref[sm:modes]{Sec.~\ref*{sm:modes} of the Supplemental Material})
\begin{equation}
    \rho_S(t_{\rm w}+\tau) = \rho_{\rm SS}(T) + \sum_{k\neq0} c_k(t_{\rm w}) R_k e^{\lambda_k\tau},
    \label{eq:postswitch}
\end{equation}
where
\begin{equation}
    c_k(t_{\rm w}) = \Tr\!\left[ L_k^\dagger \rho_S(t_{\rm w}) \right]
    \label{eq:beta}
\end{equation}
is the overlap with the $k$th relaxation mode. The energy deviation after the switch is therefore
\begin{equation}
    \Delta E(\tau) \equiv E(t_{\rm w}+\tau) - E_{\rm SS}(T)
    = \sum_{k\neq0} c_k(t_{\rm w}) \Tr\!\left[H_SR_k\right] e^{\lambda_k\tau}.
    \label{EQ:ENERGYDEVIATION}
\end{equation}
Equation~\eqref{eq:matching} implies $\Delta E(0)=0$, but it does not require the individual mode amplitudes $c_k(t_{\rm w})$ to vanish.
\begin{figure*}[!t]
    \centering
    \includegraphics[width=\textwidth]{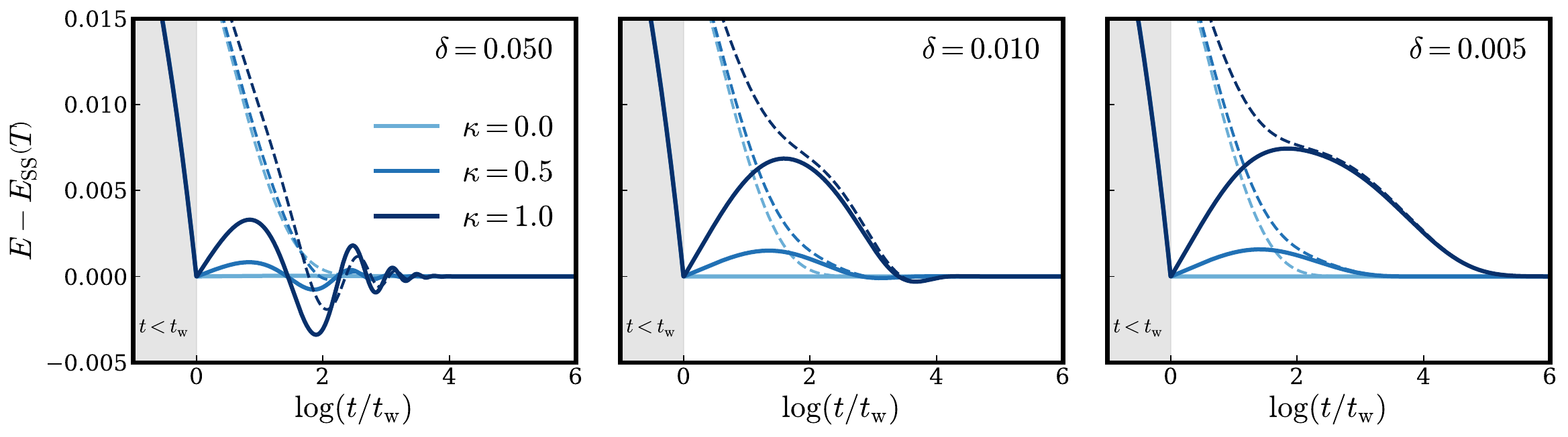}
    \caption{Kovacs response of the mean energy for different values of the ground-state splitting $\delta$
    and the bath correlation parameter $\kappa$. The vertical axis shows the deviation $E(t)-E_{\rm SS}(T)$ of the mean energy from its steady-state value at the final temperature $T$. Time is expressed as
    $\log(t/t_w)$, such that the second temperature switch
    occurs at zero. The shaded regions correspond to the
    relaxation preceding the second temperature switch,
    while the dashed lines indicate direct relaxation from
    $T_h$ to $T$. Increasing $\kappa$ enhances the amplitude
    of the Kovacs response, whereas decreasing $\delta$
    suppresses its oscillatory character. The temperature protocol and reservoir parameters
    are the same as in Fig.~\ref{fig:spectrum}.}
    \label{fig:kovacs_humps}
\end{figure*}
For a nonzero Kovacs response, at least two distinct eigenvalues must contribute to the energy deviation with nonzero weights (summed over modes sharing the same eigenvalue). The matching condition imposes an initial cancellation of these contributions, which is not preserved when they evolve with different decay rates or oscillation frequencies.

The situation is particularly simple in the degenerate case $\delta=0$ with $\kappa < 1$, in which only the stationary mode and two real relaxation modes contribute to the dynamics, namely the slow
mode $\lambda_{\rm slow}$ and the fast mode $\lambda_{\rm fast}$, as can be seen from the lower panels of Fig.~\ref{fig:spectrum}. The matching condition fixes the two energy weights to be equal in magnitude with opposite signs, such that Eq.~\eqref{EQ:ENERGYDEVIATION} reduces to
\begin{equation}
 \Delta E(\tau) = c_{\rm slow}(t_{\rm w})\Tr[H_SR_{\rm slow}]
 \left( e^{\lambda_{\rm slow}\tau}-e^{\lambda_{\rm fast}\tau} \right).
\end{equation}
The separation of the relaxation timescales of the slow and the fast mode thus determines the time dependence of the hump, while its existence requires a nonzero energy weight.

\textit{Bath-induced coherence and the Kovacs hump.—} The role of the bath-induced coherence becomes particularly transparent for finite $\delta$. Introducing the matrix elements $\rho_{ij}(t)=\langle i | \rho_S(t) | j \rangle$ of the density matrix in the eigenbasis of $H_S$, we find using the master equation \eqref{eq:redfield}:
\begin{align}
  \dot{\rho}_{00} =& \;
  \gamma_{00}^{(-)}(\omega_0)\rho_{22}
  -
  \gamma_{00}^{(+)}(\omega_0)\rho_{00} \nonumber \\
  &-
  \Gamma_{01}^{(+)}(\omega_1)\rho_{10}
  -
  \Omega_{10}^{(+)}(\omega_1)\rho_{01},
  \label{eq:rho00}
  \\
  \dot{\rho}_{11} =& \;
  \gamma_{11}^{(-)}(\omega_1)\rho_{22}
  -
  \gamma_{11}^{(+)}(\omega_1)\rho_{11} \nonumber \\
  &-
  \Gamma_{10}^{(+)}(\omega_0)\rho_{01}
  -
  \Omega_{01}^{(+)}(\omega_0)\rho_{10},
  \label{eq:rho11}
\end{align}
and $\dot{\rho}_{22}=-(\dot{\rho}_{00}+\dot{\rho}_{11})$ from trace preservation, where
the transition rates $\gamma_{00}^{(\pm)}(\omega_0)$ and $\gamma_{11}^{(\pm)}(\omega_1)$
are determined by the correlation function \eqref{eq:Gamma} (see \hyperref[sm:master]{Sec.~\ref*{sm:master} of the Supplemental Material}).
The last two terms in Eqs.~\eqref{eq:rho00} and~\eqref{eq:rho11} explicitly couple the populations $\rho_{00}$ and $\rho_{11}$ to the coherences $\rho_{01}$ and $\rho_{10}$. Their strength is controlled by the off-diagonal bath correlations and therefore by
$\kappa$. For $\kappa=0$, the cross spectral density $J_{01}$ vanishes. Consequently, the off-diagonal coefficients in Eqs.~\eqref{eq:rho00} and~\eqref{eq:rho11} vanish and, thus, the populations are determined by a closed set of equations of motion,
\begin{align}
  \dot{\rho}_{00} &=
      \gamma_{00}^{(-)}(\omega_0)\rho_{22}
      -
      \gamma_{00}^{(+)}(\omega_0)\rho_{00},
      \\
      \dot{\rho}_{11} &=
      \gamma_{11}^{(-)}(\omega_1)\rho_{22}
      -
      \gamma_{11}^{(+)}(\omega_1)\rho_{11},
  \end{align}
which is equivalent to a classical Pauli master equation \cite{Kampen1992}.
Finite $\kappa$, in contrast, opens a population--coherence feedback channel:
the common reservoir generates coherence between the two ground states, which affects the subsequent population and energy dynamics.
This distinction is reflected in the finite-splitting Kovacs response shown in Fig.~\ref{fig:kovacs_humps}. For splittings ranging from $\delta=0.05$ down to $\delta=0.005$, no appreciable response is found for $\kappa=0$, corresponding to the classical dynamics described by the Pauli master equation, whereas finite bath correlations produce a clear nonmonotonic behavior of the energy showing a characteristic Kovacs hump.

For $\delta=0.05$, the energy deviation exhibits damped oscillations, which become less pronounced as the splitting decreases.
The origin of these oscillations can be understood from Eq.~\eqref{EQ:ENERGYDEVIATION} and from the spectrum of $\mathcal{L}_T$ shown in Fig.~\ref{fig:spectrum}. At finite $\delta$, the relevant spectrum comprises two real modes and a complex-conjugate pair $\lambda_\pm=-\gamma_{\rm osc}\pm i\Omega_{\rm osc}$. The pair contributes to the energy deviation as $2|a_{\rm osc}|e^{-\gamma_{\rm osc}\tau}\cos(\Omega_{\rm osc}\tau+\phi)$, where $a_{\rm osc}=|a_{\rm osc}|e^{i\phi}=c_+(t_{\rm w})\Tr[H_SR_+]$. Thus, both the excitation of the pair at the matching time and its overlap with the energy observable are required for an oscillatory energy response.
Figure~\ref{fig:spectrum}(c) shows that the magnitudes of the energy weights of the complex pair increase with $\kappa$ for $\delta=0.05$ and $0.1$, whereas the pair is not excited for $\delta=0$.
At finite splitting, increasing $\kappa$ also reduces the damping rate of the pair, while its oscillation frequency remains approximately constant for each splitting.
In contrast to the degenerate case, the decay rate of the slow real mode is almost independent of $\kappa$ at these finite splittings [Fig.~\ref{fig:spectrum}(b)].
The oscillations in Fig.~\ref{fig:kovacs_humps} at $\delta=0.05$ are thus consistent with the increasing excitation and lifetime of the complex pair.
By contrast, the exactly degenerate dynamics is governed by the two real modes, whose separation increases with $\kappa$ [Figs.~\ref{fig:spectrum}(a) and (b)]. The smoother response observed as $\delta$ decreases in Fig.~\ref{fig:kovacs_humps} is consistent with the approach to this nonoscillatory limit.

\textit{Conclusions.—}
We have studied the Kovacs effect in a three-level open quantum system. The two transitions of the $\Lambda$ system couple to a common thermal reservoir, whose cross correlations are controlled by the parameter $\kappa$. For $\kappa=0$, the population dynamics is classical and the Kovacs response is negligible in the nearly degenerate regime considered. A finite $\kappa$ generates coherences between the lower states and leads to a typical Kovacs response of the system energy. The Redfield description employed here shows that the effect survives when the ground state degeneracy is lifted, and that the excitation of complex-conjugate relaxation modes can give rise to oscillatory Kovacs behavior. These results provide a simple model demonstrating the
emergence of a genuine quantum Kovacs effect induced by a dynamical coupling between
populations and coherences. The effect might be applicable, e.g.,
as a diagnostic tool for bath-induced coherences.

\acknowledgments
FR acknowledges support by the Georg H. Endress Foundation.
HPB would like to thank J. Dzubiella for fruitful discussions.
This work was supported by the German Research Foundation (DFG) through the
research unit FOR 5099 \textit{Reducing Complexity of Nonequilibrium Systems}.

\clearpage
\onecolumngrid
\setcounter{secnumdepth}{3}
\setcounter{section}{0}
\setcounter{equation}{0}
\setcounter{figure}{0}
\renewcommand{\thesection}{\Roman{section}}
\renewcommand{\theequation}{S\arabic{equation}}
\renewcommand{\thefigure}{S\arabic{figure}}
\renewcommand{\theHequation}{supp.\arabic{equation}}
\renewcommand{\theHfigure}{supp.\arabic{figure}}
\renewcommand{\theHsection}{supp.\arabic{section}}
\begin{center}
\large\bfseries Supplemental Material\\[4pt]
Quantum Kovacs Effect and the Role of Bath-Induced Coherence
\end{center}
\begin{center}\textbf{Contents}\end{center}
\newcommand{\suppentry}[2]{\noindent\hyperref[#1]{\ref*{#1}.\quad #2\dotfill\pageref*{#1}}\par}
\suppentry{sm:master}{Derivation of the master equation}
\suppentry{sm:modes}{Derivation of Equation~(\ref*{EQ:ENERGYDEVIATION})}
\suppentry{sm:radiation}{$\Lambda$-system coupled to the quantized radiation field}

\section{Derivation of the master equation}\label{sm:master}

Assuming weak system–bath coupling and employing the Born–Markov approximation, the interaction-picture dynamics of the three-level system is governed by the Redfield master equation \cite{BreuerPetruccione2002}

\begin{equation} \label{eq:Redfield_ME}
\frac{d}{dt}\tilde{\rho}_S(t)
=
-\int_0^\infty ds\,
\mathrm{Tr}_B
\left(\left[
\tilde{H}_I(t),
\left[
\tilde{H}_I(t-s),
\tilde{\rho}_S(t)\otimes\rho_B
\right]
\right]\right).
\end{equation}
Here and throughout the derivation, we use the notation
\begin{equation}
    \tilde{A}(t) = e^{iH_0t}\,A\,e^{-iH_0t}
\end{equation}
to indicate the transformation of an operator $A$ to the interaction picture with respect to the free Hamiltonian $H_0 = H_S + H_B$. The master equation \eqref{eq:Redfield_ME} preserves the trace and Hermiticity of the reduced density operator but does not, in general, generate completely positive dynamical maps. We have checked, however, that the states remain positive for all times in the explored region of the parameter space. The stationary bath state of the Born approximation is assumed to be the thermal Gibbs state
\begin{equation}
\rho_B
=
\frac{e^{-\beta H_B}}{Z_B},
\qquad
Z_B=\operatorname{Tr}_B(e^{-\beta H_B}),
\qquad
\beta=1/T,
\label{eq:rhoB}
\end{equation}
where $T$ denotes the bath temperature.
Expanding the nested commutators and using the relation $[A,B]^\dagger = [B^\dagger,A^\dagger]$ yields
\begin{equation} \label{eq:ME_nested}
\frac{d}{dt}\tilde{\rho}_S(t)
=
\int_0^\infty ds\,
\mathrm{Tr}_B \left( \tilde{H}_I(t-s) \,\tilde{\rho}_S(t)\otimes\rho_B \, \tilde{H}_I(t) - \tilde{H}_I(t)\tilde{H}_I(t-s) \,\tilde{\rho}_S(t)\otimes\rho_B\right) + \text{h.c.,}
\end{equation}
where h.c. denotes the Hermitian conjugate of the preceding expression.
The index $\alpha\in\{0,1\}$ labels the two transitions between the excited state $\ket{2}$ and the lower states $\ket{\alpha}$, with Bohr frequencies $\omega_0=\epsilon$ and $\omega_1=\epsilon-\delta$ . The index $\mu$ labels independent reservoir channels, and $\nu$ denotes the frequency of the bath mode. The system raising and lowering operators are eigenoperators of $H_S$, while the bath bosonic creation and annihilation operators are eigenoperators of $H_B$:
\begin{align}
\left[H_S, A_\alpha^{(\pm)}\right] &= \pm\omega_\alpha A_\alpha^{(\pm)}, \quad \left[H_B, b_\mu^\dagger(\nu) \right] = \nu \,b_\mu^\dagger(\nu), \quad \left[H_B, b_\mu(\nu)  \right] = -\nu \,b_\mu(\nu).
\end{align}
Their transformation to the interaction picture is thus given by
 \begin{equation}
     \tilde{A}_\alpha^{(\pm)}(t) = e^{\pm i\omega_\alpha t}A_\alpha^{(\pm)}, \quad \tilde{b}_{\mu}^\dagger(\nu,t) = e^{i\nu t}\,b_{\mu}^\dagger(\nu), \quad \tilde{b}_{\mu}(\nu,t) = e^{-i\nu t}\,b_{\mu}(\nu).
 \end{equation}
 The coefficients $g_{\alpha\mu}(\nu)$ are the coupling amplitudes between system transition $\alpha$ and the reservoir mode of frequency $\nu$ in channel $\mu$. Consequently, the bath operators evolve as
 \begin{equation} \label{eq:Interaction_bath_operators}
    \tilde{B}_\alpha^{(+)}(t) = \sum_{\mu} \int_{0}^{\infty}d\nu \, g_{\alpha\mu}(\nu) e^{i\nu t}\,b_{\mu}^\dagger(\nu), \quad
\tilde{B}_\alpha^{(-)}(t) = \left(\tilde{B}_\alpha^{(+)}(t)\right)^\dagger.
\end{equation}
Substituting the interaction-picture system and bath operators into the interaction Hamiltonian of the main text yields
\begin{equation} \label{eq:Interaction_Hint}
\tilde{H}_I(t)
=
\sum_{\alpha=0,1}
\left(
e^{-i\omega_\alpha t} A_\alpha^{(-)}
\otimes \tilde{B}_\alpha^{(+)}(t)
+
e^{i\omega_\alpha t} A_\alpha^{(+)}
\otimes \tilde{B}_\alpha^{(-)}(t)
\right).
\end{equation}
Substituting expression \eqref{eq:Interaction_Hint} into the master equation \eqref{eq:ME_nested}, we find
\begin{align} \label{eq:Master_eq_two_point}
\frac{d}{dt}\tilde{\rho}_{S}(t)
&=
\sum_{\alpha,\beta}
e^{i(\omega_{\alpha}-\omega_{\beta})t}
A_{\beta}^{(-)} \tilde{\rho}_{S}(t) A_{\alpha}^{(+)}
\int_0^\infty ds \, e^{i\omega_\beta s}
\left\langle
\tilde{B}_\alpha^{(-)}(t)
\tilde{B}_\beta^{(+)}(t-s)
\right\rangle
\nonumber\\
&+
\sum_{\alpha,\beta}
e^{-i(\omega_{\alpha}-\omega_{\beta})t}
A_{\beta}^{(+)} \tilde{\rho}_{S}(t) A_{\alpha}^{(-)}
\int_0^\infty ds \, e^{-i\omega_\beta s}
\left\langle
\tilde{B}_\alpha^{(+)}(t)
\tilde{B}_\beta^{(-)}(t-s)
\right\rangle
\nonumber\\
&-
\sum_{\alpha,\beta}
e^{-i(\omega_{\alpha}-\omega_{\beta})t}
A_{\alpha}^{(-)} A_{\beta}^{(+)} \tilde{\rho}_{S}(t)
\int_0^\infty ds \, e^{-i\omega_\beta s}
\left\langle
\tilde{B}_\alpha^{(+)}(t)
\tilde{B}_\beta^{(-)}(t-s)
\right\rangle
\nonumber\\
&-
\sum_{\alpha,\beta}
e^{i(\omega_{\alpha}-\omega_{\beta})t}
A_{\alpha}^{(+)} A_{\beta}^{(-)} \tilde{\rho}_{S}(t)
\int_0^\infty ds \, e^{i\omega_\beta s}
\left\langle
\tilde{B}_\alpha^{(-)}(t)
\tilde{B}_\beta^{(+)}(t-s)
\right\rangle + \mathrm{h.c.}
\end{align}
with the two-point bath correlation functions
\begin{equation}
\left\langle
\tilde{B}_\alpha^{(\pm)}(t)
\tilde{B}_\beta^{(\mp)}(t-s)
\right\rangle
\equiv
\mathrm{Tr}_B
\left(
\tilde{B}_\alpha^{(\pm)}(t)
\tilde{B}_\beta^{(\mp)}(t-s)
\rho_B
\right).
\end{equation}
Terms containing two bath creation operators or two bath annihilation operators, corresponding to the correlations $\langle\tilde{B}_\alpha^{(\pm)}(t)
\tilde{B}_\beta^{(\pm)}(t-s)\rangle$, vanish due to the structure of the Gibbs state.
Since $\left[H_B, \rho_B\right]=0$, the two-point correlation functions are time-translation invariant, i.e.
\begin{equation}
\left\langle
\tilde{B}_\alpha^{(\pm)}(t)
\tilde{B}_\beta^{(\mp)}(t-s)
\right\rangle
=
\left\langle
\tilde{B}_\alpha^{(\pm)}(s)
\tilde{B}_\beta^{(\mp)}(0)
\right\rangle.
\end{equation}
The correlation functions can be evaluated using the
thermal expectation values of the bosonic creation and annihilation operators,
\begin{equation}
\begin{aligned}
\left\langle b_\mu^\dagger(\nu)b_{\mu'}(\nu')\right\rangle
&=\delta_{\mu\mu'}\delta(\nu-\nu')N(\nu),\\
\left\langle b_\mu(\nu)b_{\mu'}^\dagger(\nu')\right\rangle
&=\delta_{\mu\mu'}\delta(\nu-\nu')[N(\nu)+1],
\end{aligned}
\end{equation}
where $N(\nu)=(e^{\beta\nu}-1)^{-1}$ denotes the Bose-Einstein
distribution. Introducing the bath spectral density matrix
\begin{equation}
J_{\alpha\beta}(\nu)
=
\sum_\mu g_{\alpha\mu}(\nu)g_{\beta\mu}^*(\nu),
\end{equation}
the two-point correlation functions thus take the form
\begin{equation}
\begin{aligned}
\left\langle
\tilde{B}_\alpha^{(+)}(s)B_\beta^{(-)}(0)
\right\rangle
&=
\int_0^\infty d\nu\,e^{i\nu s}
J_{\alpha\beta}(\nu)N(\nu),\\
\left\langle
\tilde{B}_\alpha^{(-)}(s)B_\beta^{(+)}(0)
\right\rangle
&=
\int_0^\infty d\nu\, e^{-i\nu s}
J_{\alpha\beta}^*(\nu)[N(\nu)+1].
\end{aligned}
\end{equation}
The Redfield coefficients are defined by the Fourier integrals of these bath correlation functions over positive time differences
\begin{equation}
    \Gamma_{\alpha\beta}^{(\pm)}(\omega)
    \equiv
    \int_0^\infty ds\, e^{\mp i\omega s}
    \left\langle
    \tilde{B}_\alpha^{(\pm)}(s)
    \tilde{B}_\beta^{(\mp)}(0)
    \right\rangle.
    \label{sm:Gamma}
\end{equation}
Using %
the relation
\begin{equation}
    \int_0^\infty ds\,e^{\pm i(\nu-\omega)s}
    =
    \pi\delta(\nu-\omega)
    \pm i\mathcal{P}\left(\frac{1}{\nu-\omega}\right),
\end{equation}
the Redfield coefficients can be expressed as
\begin{equation}
\begin{aligned}
\Gamma_{\alpha\beta}^{(+)}(\omega)
={}&
\pi J_{\alpha\beta}(\omega)N(\omega)
+i\mathcal{P}\int_0^\infty d\nu\,
\frac{J_{\alpha\beta}(\nu)N(\nu)}{\nu-\omega},
\\
\Gamma_{\alpha\beta}^{(-)}(\omega)
={}&
\pi J_{\alpha\beta}^*(\omega)[N(\omega)+1]
+i\mathcal{P}\int_0^\infty d\nu\,
\frac{J_{\alpha\beta}^*(\nu)[N(\nu)+1]}{\omega-\nu}.
\end{aligned}
\label{eq:Redfield_coefficients}
\end{equation}
Here, $\mathcal{P}$ denotes the Cauchy principal value and $\omega>0$ is considered a fixed positive transition frequency. The Redfield coefficients constitute the elements of the
$2\times2$ matrices $\boldsymbol{\Gamma}^{(\pm)}(\omega)$,
defined by
\begin{equation}
    \left[\boldsymbol{\Gamma}^{(\pm)}(\omega)\right]_{\alpha\beta}
    \equiv
    \Gamma_{\alpha\beta}^{(\pm)}(\omega).
\end{equation}
These matrices admit a unique decomposition
\begin{equation}
    \boldsymbol{\Gamma}^{(\pm)}(\omega)
    =
    \frac{1}{2}\boldsymbol{\gamma}^{(\pm)}(\omega)
    +i\boldsymbol{S}^{(\pm)}(\omega),
\end{equation}
where the Hermitian matrices $\boldsymbol{\gamma}^{(\pm)}(\omega)$ and $\boldsymbol{S}^{(\pm)}(\omega)$ are defined by
\begin{equation}
\begin{aligned}
\boldsymbol{\gamma}^{(\pm)}(\omega)
&=
\boldsymbol{\Gamma}^{(\pm)}(\omega)
+\boldsymbol{\Gamma}^{(\pm)\dagger}(\omega), \quad
i\boldsymbol{S}^{(\pm)}(\omega)
=
\frac{1}{2}
\left(
\boldsymbol{\Gamma}^{(\pm)}(\omega)
-\boldsymbol{\Gamma}^{(\pm)\dagger}(\omega)
\right).
\end{aligned}
\end{equation}
Both $\boldsymbol{\gamma}^{(\pm)}(\omega)$ and
$\boldsymbol{S}^{(\pm)}(\omega)$ are Hermitian by construction. Evaluating their corresponding matrix elements using Eq.~\eqref{eq:Redfield_coefficients} yields
\begin{equation}
\begin{aligned}
\gamma_{\alpha\beta}^{(\pm)}(\omega)
=
\int_{-\infty}^{\infty} ds\,
e^{\mp i\omega s}
\left\langle
\tilde{B}_\alpha^{(\pm)}(s)
\tilde{B}_\beta^{(\mp)}(0)
\right\rangle
=
\begin{cases}
\displaystyle
2\pi J_{\alpha\beta}(\omega)N(\omega),
&\\[8pt]
\displaystyle
2\pi J_{\alpha\beta}^*(\omega)[N(\omega)+1],
&
\end{cases}
\end{aligned}
\label{eq:dissipative_rates}
\end{equation}
and
\begin{equation}
\begin{aligned}
S_{\alpha\beta}^{(\pm)}(\omega)
&=
\begin{cases}
\displaystyle
\mathcal{P}\int_0^\infty d\nu\,
\frac{J_{\alpha\beta}(\nu)N(\nu)}
{\nu-\omega},
 \\[12pt]
\displaystyle
\mathcal{P}\int_0^\infty d\nu\,
\frac{J_{\alpha\beta}^*(\nu)[N(\nu)+1]}
{\omega-\nu}.
\end{cases}
\end{aligned}
\end{equation}
The matrices $\gamma^{(\pm)}(\omega)$ determine the dissipative coefficients. Their positive semidefiniteness follows from the definition of the spectral density matrix in terms of the coupling amplitudes in Eq.~(S14) and the nonnegativity of the thermal factors $N(\omega)$ and $N(\omega)+1$. The matrices $S^{(\pm)}(\omega)$ determine the Lamb shift contributions.
Evaluating the Hermitian-conjugate contributions in Eq.~\eqref{eq:Master_eq_two_point} and expressing the result in terms of the Redfield coefficients, we obtain
\begin{align} \label{eq:Interaction_ME}
\frac{d}{dt}\tilde{\rho}_{S}(t)
&=
\sum_{\alpha,\beta}
\Gamma_{\alpha\beta}^{(-)}(\omega_\beta)
e^{i(\omega_{\alpha}-\omega_{\beta})t}
\Bigl(
A_{\beta}^{(-)} \tilde{\rho}_{S}(t) A_{\alpha}^{(+)}
-
A_{\alpha}^{(+)} A_{\beta}^{(-)} \tilde{\rho}_{S}(t)
\Bigr)
\nonumber\\
&+
\sum_{\alpha,\beta}
\Gamma_{\alpha\beta}^{(+)}(\omega_\beta)
e^{-i(\omega_{\alpha}-\omega_{\beta})t}
\Bigl(
A_{\beta}^{(+)} \tilde{\rho}_{S}(t) A_{\alpha}^{(-)}
-
A_{\alpha}^{(-)} A_{\beta}^{(+)} \tilde{\rho}_{S}(t)
\Bigr) \nonumber\\
&+
\sum_{\alpha,\beta}
\Omega_{\alpha\beta}^{(-)}(\omega_\alpha)
e^{i(\omega_{\alpha}-\omega_{\beta})t}
\Bigl(
A_{\beta}^{(-)} \tilde{\rho}_{S}(t) A_{\alpha}^{(+)}
-
\tilde{\rho}_{S}(t) A_{\alpha}^{(+)} A_{\beta}^{(-)}
\Bigr)
\nonumber\\
&+
\sum_{\alpha,\beta}
\Omega_{\alpha\beta}^{(+)}(\omega_\alpha)
e^{-i(\omega_{\alpha}-\omega_{\beta})t}
\Bigl(
A_{\beta}^{(+)} \tilde{\rho}_{S}(t) A_{\alpha}^{(-)}
-
\tilde{\rho}_{S}(t)A_{\alpha}^{(-)} A_{\beta}^{(+)}
\Bigr).
\end{align}
Here we used the Hermiticity of $\boldsymbol{\gamma}^{(\pm)}(\omega)$ and
$\boldsymbol{S}^{(\pm)}(\omega)$, exchanged the summation indices
$\alpha\leftrightarrow\beta$ in the Hermitian-conjugate contributions,
and introduced the coefficients
\begin{equation}
\begin{aligned}
\Omega_{\alpha\beta}^{(\pm)}(\omega)
\equiv
\left[\Gamma_{\beta\alpha}^{(\pm)}(\omega)\right]^*&=
\frac{1}{2}\gamma_{\alpha\beta}^{(\pm)}(\omega)
-iS_{\alpha\beta}^{(\pm)}(\omega).
\end{aligned}
\end{equation}
We retain the nonsecular terms in Eq.\,\eqref{eq:Interaction_ME}.
In the nearly degenerate regime $\delta\ll\epsilon$, their characteristic oscillation timescale $\tau_S\sim1/\delta$
can become comparable to or larger than the system relaxation timescale $\tau_R$. In this regime, the secular approximation, which relies on the separation
of timescales $\tau_S\ll\tau_R$, is not justified.
Transforming Eq.\,\eqref{eq:Interaction_ME} back to the Schrödinger picture eliminates the explicitly time-dependent phase factors and restores the Hamiltonian
contribution $-i[H_S,\rho_S(t)]$, yielding the Redfield master equation
\begin{align}
    \frac{d}{dt}\rho_{S}(t)&= \mathcal{L}_T\left[\rho_{S}(t)\right] \nonumber \\ \nonumber
    &=-i\left[H_S, \rho_{S}(t)\right]\\ \nonumber
    &+\sum_{\alpha,\beta}\Gamma_{\alpha\beta}^{(-)}(\omega_\beta)\,
    \Bigl( A_{\beta}^{(-)} \rho_{S}(t) A_{\alpha}^{(+)} - A_{\alpha}^{(+)} A_{\beta}^{(-)} \rho_{S}(t) \Bigr)
    \\\nonumber&+ \sum_{\alpha,\beta} \Gamma_{\alpha\beta}^{(+)}(\omega_\beta)
    \Bigl( A_{\beta}^{(+)} \rho_{S}(t) A_{\alpha}^{(-)} - A_{\alpha}^{(-)} A_{\beta}^{(+)} \rho_{S}(t) \Bigr)
    \\\nonumber
    &+ \sum_{\alpha,\beta} \Omega_{\alpha\beta}^{(-)}(\omega_\alpha)
    \Bigl( A_{\beta}^{(-)} \rho_{S}(t) A_{\alpha}^{(+)} - \rho_{S}(t)A_{\alpha}^{(+)} A_{\beta}^{(-)} \Bigr)
    \\&+ \sum_{\alpha,\beta} \Omega_{\alpha\beta}^{(+)}(\omega_\alpha)
    \Bigl( A_{\beta}^{(+)} \rho_{S}(t) A_{\alpha}^{(-)} - \rho_{S}(t)A_{\alpha}^{(-)} A_{\beta}^{(+)} \Bigr).
    \label{eq:Schroedinger_Markovian_Redfield}
\end{align}
The generator $\mathcal{L}_T$ depends on the bath temperature through the Redfield coefficients. Evaluating the matrix elements of
Eq.~\eqref{eq:Schroedinger_Markovian_Redfield}
in the energy eigenbasis of $H_S$ yields
the following closed set of equations of motion,
\begin{align}
    \dot{\rho}_{00}
    =&\,\gamma_{00}^{(-)}(\omega_0)\rho_{22}
    -\gamma_{00}^{(+)}(\omega_0)\rho_{00}
    -\Gamma_{01}^{(+)}(\omega_1)\rho_{10}
    -\Omega_{10}^{(+)}(\omega_1)\rho_{01},
    \\
    \dot{\rho}_{11}
    =&\,\gamma_{11}^{(-)}(\omega_1)\rho_{22}
    -\gamma_{11}^{(+)}(\omega_1)\rho_{11}
    -\Gamma_{10}^{(+)}(\omega_0)\rho_{01}
    -\Omega_{01}^{(+)}(\omega_0)\rho_{10},
    \\
    \dot{\rho}_{01}
    =&\,\left[
    i\delta
    -\Gamma_{00}^{(+)}(\omega_0)
    -\Omega_{11}^{(+)}(\omega_1)
    \right]\rho_{01}
    +\left[
    \Gamma_{10}^{(-)}(\omega_0)
    +\Omega_{10}^{(-)}(\omega_1)
    \right]\rho_{22}
    \nonumber\\
    &-\Omega_{01}^{(+)}(\omega_0)\rho_{00}
    -\Gamma_{01}^{(+)}(\omega_1)\rho_{11},
\end{align}
where $\rho_{22}=1-(\rho_{00}+\rho_{11})$ and
$\rho_{10}=\rho_{01}^{*}$.
The coherences between the excited state and the ground state manifold obey
\begin{align}
    \dot{\rho}_{02}
    =&\,\left[
    i\omega_0
    -\sum_{\alpha=0}^{1}
    \Omega_{\alpha\alpha}^{(-)}(\omega_\alpha)
    -\Gamma_{00}^{(+)}(\omega_0)
    \right]\rho_{02}
    -\Gamma_{01}^{(+)}(\omega_1)\rho_{12},
    \\
    \dot{\rho}_{12}
    =&\,\left[
    i\omega_1
    -\sum_{\alpha=0}^{1}
    \Omega_{\alpha\alpha}^{(-)}(\omega_\alpha)
    -\Gamma_{11}^{(+)}(\omega_1)
    \right]\rho_{12}
    -\Gamma_{10}^{(+)}(\omega_0)\rho_{02},
\end{align}
with $\rho_{20}=\rho_{02}^{*}$ and
$\rho_{21}=\rho_{12}^{*}$.
These elements form a separate homogeneous subsystem,
such that initially vanishing $\rho_{02}$ and
$\rho_{12}$ remain zero throughout the evolution.
For such initial conditions, the dynamics
is restricted to the invariant five-dimensional subspace
\begin{equation}
    \mathcal{V}_5
    =
    \mathrm{span}
    \left\{
    |0\rangle\langle 0|,
    |1\rangle\langle 1|,
    |2\rangle\langle 2|,
    |0\rangle\langle 1|,
    |1\rangle\langle 0|
    \right\}.
\end{equation}
Within this subspace, the populations and ground state
coherences are coupled via the off-diagonal
bath-correlation coefficients, allowing for their
generation and subsequent feedback into the population
dynamics.
In the special case of an exactly degenerate ground state manifold $\delta=0$, the transition frequencies $\omega_1 $ and $\omega_0$ coincide. The corresponding Redfield coefficients can therefore be combined, allowing Eq.\,\eqref{eq:Schroedinger_Markovian_Redfield} to be expressed in GKSL form
\begin{align}
\frac{d}{dt}\rho_{S}(t)&= \nonumber
-i\left[H_S + H_\text{LS}, \rho_{S}(t)\right]\\ \nonumber
&+\sum_{\alpha,\beta}
\gamma_{\alpha\beta}^{(-)}(\omega_0)
\left(A_\beta^{(-)} \rho_{S}(t) A_\alpha^{(+)}-\frac12
\{A_\alpha^{(+)} A_\beta^{(-)},\rho_{S}(t)\}\right) \\
&+\sum_{\alpha,\beta}
\gamma_{\alpha\beta}^{(+)}(\omega_0)
\left(
A_\beta^{(+)} \rho_{S}(t) A_\alpha^{(-)}
- \frac12 \{A_\alpha^{(-)} A_\beta^{(+)},\rho_{S}(t)\}\right),
\label{eq:GKSL}
\end{align}
with the Lamb shift Hamiltonian
\begin{align}
    H_{\mathrm{LS}} &= \sum_{\alpha,\beta} \left(S_{\alpha\beta}^{(-)}(\omega_0)A_\alpha^{(+)} A_\beta^{(-)} +S_{\alpha\beta}^{(+)}(\omega_0)A_\alpha^{(-)} A_\beta^{(+)}\right).
\end{align}
Since $\boldsymbol{\gamma}^{(\pm)}(\omega_0)$ is Hermitian
and positive semidefinite, it admits a unitary eigendecomposition
\begin{equation}
    \boldsymbol{\gamma}^{(\pm)}(\omega_0)
    =
    U^{(\pm)}D^{(\pm)}(\omega_0)U^{(\pm)\dagger},
\end{equation}
where $U^{(\pm)}$ are unitary matrices and
$D^{(\pm)}=\operatorname{diag}(\gamma_0^{(\pm)}(\omega_0),\gamma_1^{(\pm)}(\omega_0))$
contain the nonnegative dissipation rates $\gamma_k^{(\pm)}(\omega_0)\geq0$.
Introducing the corresponding collective jump operators
\begin{equation}
L_k^{(\pm)}
=
\sum_{\alpha=0,1}
U_{\alpha k}^{(\pm)*}A_\alpha^{(\pm)},
\end{equation}
the master equation can be expressed in canonical GKSL form
\begin{align}
\frac{d}{dt}\rho_S(t)
=&-i[H_S+H_{\mathrm{LS}},\rho_S(t)]\\
&+\sum_{k=0}^{1}
\gamma_k^{(-)}(\omega_0)
\left(
L_k^{(-)}\rho_S(t)L_k^{(-)\dagger}
-\frac12
\left\{
L_k^{(-)\dagger}L_k^{(-)},
\rho_S(t)
\right\}
\right) \\
&+\sum_{k=0}^{1}
\gamma_k^{(+)}(\omega_0)
\left(
L_k^{(+)}\rho_S(t)L_k^{(+)\dagger}
-\frac12
\left\{
L_k^{(+)\dagger}L_k^{(+)},
\rho_S(t)
\right\}
\right).
\end{align}
For the spectral density matrix of the main text, the eigenvectors of the dissipative matrices are the symmetric and antisymmetric combinations of the two transition channels, with rates proportional to $1+\kappa$ and $1-\kappa$, respectively.

\section{Derivation of Equation~\texorpdfstring{(\ref{EQ:ENERGYDEVIATION})}{(16)}}\label{sm:modes}

After the second temperature switch from $T_c$ to $T$ at the waiting
time $t_{\mathrm{w}}$, the post-matching state evolves according to
\begin{equation} \label{eq:Post-switch-evolution}
    \rho_S(t_{\mathrm{w}}+\tau)
    =
    e^{\tau\mathcal{L}_T}\rho_S(t_{\mathrm{w}}),
\end{equation}
where $\tau=t-t_{\mathrm{w}}$ denotes the time elapsed since the
second temperature switch.
Since the generator $\mathcal{L}_T$ is diagonalizable, its right
eigenoperators $R_k$, satisfying
\begin{equation} \label{eq:Right_eigvec_property}
    \mathcal{L}_T R_k = \lambda_k R_k,
\end{equation}
form a complete basis in Liouville space. The corresponding left
eigenoperators $L_k$ satisfy
\begin{equation}
    \mathcal{L}_T^\dagger L_k
    =
    \lambda_k^* L_k
\end{equation}
and are chosen to obey the biorthonormality condition
\begin{equation}
    \mathrm{Tr}\left[L_k^\dagger R_l\right]
    =
    \delta_{kl}.
\end{equation}
We label the unique stationary mode at temperature $T$ by $k=0$,
such that
\begin{equation}
    R_0=\rho_{\mathrm{SS}}(T),
    \qquad \lambda_0=0.
\end{equation}
By completeness of the right eigenoperators, the state at the waiting time
can be expanded as
\begin{equation} \label{eq:expansion}
    \rho_S(t_{\mathrm{w}})
    =
    \rho_{\mathrm{SS}}(T)
    +
    \sum_{k\neq0}c_k(t_{\mathrm{w}})R_k.
\end{equation}
Substituting this expansion into
Eq.\,\eqref{eq:Post-switch-evolution} and using the eigenvalue
relation \eqref{eq:Right_eigvec_property}, we obtain
\begin{equation} \label{eq:post_switch_state}
    \rho_S(t_{\mathrm{w}}+\tau)
    =
    \rho_{\mathrm{SS}}(T)
    +
    \sum_{k\neq0}
    c_k(t_{\mathrm{w}})
    e^{\lambda_k\tau}R_k.
\end{equation}
The expansion coefficients follow by projecting
Eq.\,\eqref{eq:expansion} onto the corresponding left
eigenoperators and applying the biorthonormality condition,
yielding
\begin{equation}
    c_k(t_{\mathrm{w}})
    =
    \mathrm{Tr}\left[
        L_k^\dagger
        \left(
            \rho_S(t_{\mathrm{w}})
            -
            \rho_{\mathrm{SS}}(T)
        \right)
    \right],
    \qquad k\neq0.
\end{equation}
The post-switch energy deviation from its stationary value at temperature $T$ is given by
\begin{equation}
    \Delta E(\tau)
    =
    \mathrm{Tr}\left[
        H_S\left(
            \rho_S(t_{\mathrm{w}}+\tau)
            -
            \rho_{\mathrm{SS}}(T)
        \right)
    \right].
\end{equation}
Substituting the mode expansion \eqref{eq:post_switch_state}, we obtain
\begin{equation}
    \Delta E(\tau)
    =
    \sum_{k\neq0}
    c_k(t_{\mathrm{w}})
    e^{\lambda_k\tau}
    \mathrm{Tr}\left[H_SR_k\right].
    \label{sm:energydeviation}
\end{equation}

The expansion coefficient $c_k(t_{\mathrm{w}})$ quantifies the amplitude of the relaxation mode $R_k$ in the deviation of the state at the waiting time from the stationary state, $\rho_S(t_{\mathrm{w}})-\rho_{\mathrm{SS}}(T)$, while the overlap $\mathrm{Tr}[H_SR_k]$ determines its contribution to the mean energy.
The Kovacs condition constrains the sum of these contributions to vanish at time $t=t_{\mathrm{w}}$, without requiring the individual mode amplitudes to vanish.
Since the modes generally evolve with different relaxation rates and oscillation frequencies, this initial cancellation is not preserved during the subsequent evolution, giving rise to a finite energy deviation.
The real parts of the eigenvalues $\lambda_k$ determine the relaxation timescales, whereas their imaginary parts account for the oscillatory behavior of the contributing modes.
The eigenmode expansion thus connects the amplitude, duration, and oscillatory character of the Kovacs response discussed in the main text to the spectral properties of the dynamical generator and the deviation $\rho_S(t_{\mathrm{w}})-\rho_{\mathrm{SS}}(T)$.

\section{\texorpdfstring{$\Lambda$}{Lambda}-system coupled to the quantized radiation field}\label{sm:radiation}

A physical example of a bath capable of generating correlations
between the considered transitions of the three-level $\Lambda$ system and
thus inducing coherence between the two ground states is the
quantized radiation field. In this context, the $\Lambda$ system
can be realized by three atomic or molecular energy levels. In the following we use the CGS unit system.
We consider the free quantized radiation field as a continuum of
bosonic modes, described by the Hamiltonian
\begin{equation} \label{eq:radiation_hamiltonian}
    H_B =
    \sum_{\sigma=\pm}
    \int_{\mathbb{R}^3} d^3k\,
    \hbar\nu_{\mathbf{k}}\,
    b_\sigma^\dagger(\mathbf{k})b_\sigma(\mathbf{k}).
\end{equation}
Each mode is labeled by a wave vector $\mathbf{k}$, satisfying the dispersion relation
$\nu_{\mathbf{k}}=c|\mathbf{k}|$
and corresponding transverse unit polarization vectors $\mathbf{e}_\sigma(\mathbf{k})$ satisfying the conditions
\begin{align}
    \mathbf{k}\cdot\mathbf{e}_\sigma(\mathbf{k})&=0 \\
    \mathbf{e}_\sigma(\mathbf{k})\cdot
    \mathbf{e}_{\sigma'}(\mathbf{k})
    &=\delta_{\sigma\sigma'} \\ \label{eq:normalization_polarization}
    \sum_{\sigma=\pm}
    e_\sigma^i(\mathbf{k})e_\sigma^j(\mathbf{k})
    &=
    \delta_{ij}-\frac{k_i k_j}{|\mathbf{k}|^2}.
\end{align}
The index $\sigma=\pm$ labels the two transverse polarization modes.
The operators $b_\sigma(\mathbf{k})$ and
$b_\sigma^\dagger(\mathbf{k})$ annihilate and create
photons with wave vector $\mathbf{k}$ and polarization $\mathbf{e}_\sigma(\mathbf{k})$. They obey the commutation relations
\begin{align}
[b_\sigma(\mathbf{k}),
b_{\sigma'}(\mathbf{k}')]&= [b^\dagger_\sigma(\mathbf{k}),
b^\dagger_{\sigma'}(\mathbf{k}')]=0\\
[b_\sigma(\mathbf{k}),
b_{\sigma'}^\dagger(\mathbf{k}')]&=
\delta_{\sigma\sigma'}
\delta^{(3)}(\mathbf{k}-\mathbf{k}').
\end{align}
Expressing the Hamiltonian \eqref{eq:radiation_hamiltonian} in spherical coordinates, we obtain
\begin{equation}
    H_B =
    \sum_{\sigma=\pm}
    \int_0^\infty d\nu_{\mathbf{k}}\,\frac{\hbar\nu_{\mathbf{k}}^3}{c^3}
    \int_{S^2} d\Omega \,
    b_\sigma^\dagger\left(\frac{\nu_{\mathbf{k}}}{c}\hat{\mathbf{k}}\right)
    b_\sigma\left(\frac{\nu_{\mathbf{k}}}{c}\hat{\mathbf{k}}\right)
    \label{eq:radiation_hamiltonian_spherical},
\end{equation}
where $\hat{\mathbf{k}} = \frac{\mathbf{k}}{\vert\mathbf{k}\vert} \in {S^2}$ is the normalized wave vector on the unit sphere parametrized by the solid angle $d\Omega$.
The spherical harmonics $Y_{\ell m}(\hat{\mathbf{k}})$
form a complete orthonormal basis of $L^2(S^2)$, which allows us to
expand both the creation and
annihilation operators at a fixed frequency $\nu_{\mathbf{k}}$ and
polarization $\sigma$ as
\begin{align}
    b_\sigma^\dagger\left(\frac{\nu_{\mathbf{k}}}{c}\hat{\mathbf{k}}\right)
    &=
    \sum_{\ell=0}^{\infty}\sum_{m=-\ell}^{\ell}
    Y_{\ell m}^{*}(\hat{\mathbf{k}})
    \tilde{b}_{\sigma\ell m}^{\dagger}(\nu_{\mathbf{k}}), \\
    b_\sigma\left(\frac{\nu_{\mathbf{k}}}{c}\hat{\mathbf{k}}\right)
    &=
    \sum_{\ell=0}^{\infty}\sum_{m=-\ell}^{\ell}
    Y_{\ell m}(\hat{\mathbf{k}})
    \tilde{b}_{\sigma\ell m}(\nu_{\mathbf{k}}),
\end{align}
where the operator-valued expansion coefficients are given by
\begin{align}
    \tilde{b}_{\sigma\ell m}^{\dagger}(\nu_{\mathbf{k}})
    &=
    \int_{S^2}d\Omega\,
    Y_{\ell m}(\hat{\mathbf{k}})
    b_\sigma^\dagger\left(\frac{\nu_{\mathbf{k}}}{c}\hat{\mathbf{k}}\right), \\
    \tilde{b}_{\sigma\ell m}(\nu_{\mathbf{k}})
    &=
    \int_{S^2}d\Omega \,
    Y_{\ell m}^{*}(\hat{\mathbf{k}})
    b_\sigma\left(\frac{\nu_{\mathbf{k}}}{c}\hat{\mathbf{k}}\right).
\end{align}
Inserting this expansion into the Hamiltonian eq.\,\eqref{eq:radiation_hamiltonian_spherical}
and using the orthonormality relation
\begin{equation}
    \int_{S^2}d\Omega_{\mathbf{k}}\,
    Y_{\ell m}^{*}(\hat{\mathbf{k}})
    Y_{\ell' m'}(\hat{\mathbf{k}})
    =
    \delta_{\ell\ell'}\delta_{mm'}
\end{equation}
of the spherical harmonics, we obtain
\begin{equation}
    H_B =
    \sum_{\sigma=\pm}
    \sum_{\ell=0}^{\infty}\sum_{m=-\ell}^{\ell}
    \int_0^\infty d\nu_{\mathbf{k}}\,
    \frac{\hbar\nu_{\mathbf{k}}^3}{c^3}
    \tilde{b}_{\sigma\ell m}^{\dagger}(\nu_{\mathbf{k}})
    \tilde{b}_{\sigma\ell m}(\nu_{\mathbf{k}}).
\end{equation}
By rescaling the creation and annihilation operators via
\begin{align}
    b_{\sigma\ell m}^{\dagger}(\nu_{\mathbf{k}})
    &=
    \frac{\nu_{\mathbf{k}}}{c^{3/2}}
    \tilde{b}_{\sigma\ell m}^{\dagger}(\nu_{\mathbf{k}}), \\
    b_{\sigma\ell m}(\nu_{\mathbf{k}})
    &=
    \frac{\nu_{\mathbf{k}}}{c^{3/2}}
    \tilde{b}_{\sigma\ell m}(\nu_{\mathbf{k}}),
\end{align}
the Hamiltonian of the free quantized radiation field acquires the form we assumed in Eq.(2),
\begin{equation}
    H_B =
    \sum_{\mu}
    \int_0^\infty d\nu_{\mathbf{k}}\,\hbar\nu_{\mathbf{k}}\,
    b_{\mu}^{\dagger}(\nu_{\mathbf{k}})
    b_{\mu}(\nu_{\mathbf{k}}),
\end{equation}
where the independent bath channels are labeled by the multi-index
\begin{equation}
    \mu = (\sigma,\ell,m), \qquad
\sigma \in \{+,-\}, \quad
\ell \in \mathbb{N}_0, \quad
m \in \{-\ell,\ldots,\ell\}.
\end{equation}
The rescaled operators satisfy the bosonic
commutation relations
\begin{equation}
    \left[
    b_{\mu}(\nu_{\mathbf{k}}),
    b_{\mu'}^{\dagger}(\nu_{\mathbf{k}}')
    \right]
    =
    \delta_{\mu \mu'}
    \delta(\nu_{\mathbf{k}}-\nu_{\mathbf{k}}')
\end{equation}

The interaction between the $\Lambda$-system and the radiation field is described in the dipole approximation
\begin{equation} \label{eq:interaction_hamiltonian}
    H_\text{int} = -\mathbf{D} \cdot \mathbf{E},
\end{equation}
where $\mathbf{D}$ denotes the dipole operator of the three-level system and $\mathbf{E}$ the Schrödinger picture electric field operator, which reads
\begin{equation} \label{eq:electric_field_operator}
    \mathbf{E}
    =
    i\sum_{\mu}
    \int_0^\infty d\nu_{\mathbf{k}}\,
    \sqrt{\frac{\hbar\nu_{\mathbf{k}}^3}{(2\pi)^2c^3}}
    \int_{S^2}d\Omega\,
    \mathbf{e}_\sigma(\mathbf{k})
    \left[
        Y_{\ell m}(\hat{\mathbf{k}})
        b_\mu(\nu_{\mathbf{k}})
        -
        Y_{\ell m}^*(\hat{\mathbf{k}})
        b_\mu^\dagger(\nu_{\mathbf{k}})
    \right].
\end{equation}
in spherical coordinates and using the spherical harmonics.
Expanding the dipole operator in terms of the system raising and lowering operators and including only the dipole-allowed transitions, we obtain
\begin{equation} \label{eq:dipole_operator}
    \mathbf{D} = \sum_{\alpha \in \{0,1\}} \left( \mathbf{d}_{\alpha} A_\alpha^{(-)} +  \mathbf{d}_{\alpha}^* A_\alpha^{(+)} \right).
\end{equation}
Here $\mathbf{d}_{\alpha} = \bra{\alpha}\mathbf{D}\ket{2}$ denotes the dipole moment of the transition $\ket{2}\rightarrow \ket{\alpha}$. Inserting Eq.\eqref{eq:dipole_operator} and Eq.\eqref{eq:electric_field_operator} into the interaction Hamiltonian Eq.\eqref{eq:interaction_hamiltonian} and applying the rotating wave approximation, we obtain
\begin{equation}
    H_\text{int}^{\text{RWA}}
    =
    \sum_{\alpha\in\{0,1\}}\sum_\mu
    \int_0^\infty d\nu_{\mathbf{k}}\,
    \left[
        g_{\alpha\mu}(\nu_{\mathbf{k}})
        A_\alpha^{(-)}\otimes b_\mu^\dagger(\nu_{\mathbf{k}})
        +
        g_{\alpha\mu}^*(\nu_{\mathbf{k}})
        A_\alpha^{(+)}\otimes b_\mu(\nu_{\mathbf{k}})
    \right],
\end{equation}
where the coupling coefficients are given by
\begin{equation}
    g_{\alpha\mu}(\nu_{\mathbf{k}})
    =
    i\sqrt{\frac{\hbar\nu_{\mathbf{k}}^3}{(2\pi)^2c^3}}
    \int_{S^2}d\Omega\,
    \left(\mathbf{d}_\alpha\cdot
    \mathbf{e}_\sigma(\mathbf{k})\right)
    Y_{\ell m}^*(\hat{\mathbf{k}}).
\end{equation}
Note that this interaction is of the form assumed in Eq.~(3) of the main text. The corresponding elements of the spectral density tensor defined by Eq.~(6) become
\begin{equation}
    J_{\alpha\beta}(\nu_{\mathbf{k}})
    =
    \frac{\hbar\nu_{\mathbf{k}}^3}{(2\pi)^2c^3}
    \sum_{\sigma=\pm}
    \int_{S^2}d\Omega\,
    \left(\mathbf{d}_\alpha\cdot
    \mathbf{e}_\sigma(\mathbf{k})\right)
    \left(\mathbf{d}_\beta^{*}\cdot
    \mathbf{e}_\sigma(\mathbf{k})\right),
\end{equation}
where we made use of the completeness relation of the spherical harmonics,
\begin{equation}
    \sum_{\ell,m}
    Y_{\ell m}^{*}(\hat{\mathbf{k}})
    Y_{\ell m}(\hat{\mathbf{k}}')
    =
    \delta_{S^2}(\hat{\mathbf{k}},\hat{\mathbf{k}}').
\end{equation}

Using the completeness relation of the transverse polarization vectors,
Eq.\,\eqref{eq:normalization_polarization}, together with the angular integration identity
\begin{equation}
    \int_{S^2}d\Omega\,
    \left(
        \delta_{ij}-\frac{k_i k_j}{|\mathbf{k}|^2}
    \right)
    =
    \frac{8\pi}{3}\delta_{ij},
\end{equation}
the spectral density tensor is found to be
\begin{equation}
    J_{\alpha\beta}(\nu_{\mathbf{k}})
    =
    \frac{2\hbar\nu_{\mathbf{k}}^3}{3\pi c^3}
    \mathbf{d}_\alpha\cdot\mathbf{d}_\beta^*.
\end{equation}
The normalized correlation parameter therefore takes the form
\begin{equation}\label{eq:kappa_dipole}
    \kappa
    =
    \frac{|J_{01}(\nu_{\mathbf{k}})|}
    {\sqrt{J_{00}(\nu_{\mathbf{k}})J_{11}(\nu_{\mathbf{k}})}}
    =
    \frac{|\mathbf{d}_0\cdot\mathbf{d}_1^*|}
    {|\mathbf{d}_0||\mathbf{d}_1|}.
\end{equation}
By the Cauchy--Schwarz inequality, $0\leq\kappa\leq 1$.
For real transition dipole moments, this reduces to
$\kappa=|\cos\theta|$, where $\theta$ denotes the angle between the two dipole moments. In particular, orthogonal dipole moments yield $\kappa=0$, whereas parallel or antiparallel dipole moments yield $\kappa=1$. For complex transition dipole moments, $\kappa=1$ whenever the two dipole vectors are proportional.

Finally, we emphasize that $\kappa$ is independent of the particular orthonormal basis chosen to represent the radiation field. Under a unitary transformation of the basis
of bath modes, the coupling coefficients transform as
\begin{equation}
    g'_{\alpha\mu}(\nu)
    =
    \sum_{\mu'}U_{\mu\mu'}g_{\alpha\mu'}(\nu).
\end{equation}
The corresponding spectral density tensor satisfies
\begin{align}
    J'_{\alpha\beta}(\nu)
    &=
    \sum_\mu
    g'_{\alpha\mu}(\nu)g_{\beta\mu}^{\prime *}(\nu)
    \nonumber\\
    &=
    \sum_{\mu',\mu''}
    g_{\alpha\mu'}(\nu)g_{\beta\mu''}^*(\nu)
    \sum_\mu U_{\mu\mu'}U_{\mu\mu''}^*
    \nonumber\\
    &=
    \sum_{\mu'}
    g_{\alpha\mu'}(\nu)g_{\beta\mu'}^*(\nu)
    =
    J_{\alpha\beta}(\nu),
\end{align}
where we used the unitarity of $U$. This shows that the correlation parameter is determined by the relative orientation of the transition dipole moments and independent of the orthonormal basis of bath modes chosen.

For atomic eigenstates with well-defined magnetic quantum numbers along a common quantization axis, electric-dipole selection rules generally restrict the transition dipole vectors to be either proportional or mutually orthogonal, yielding $\kappa = 1$ or $\kappa = 0$, respectively. Intermediate values of $\kappa$ can arise in systems with reduced symmetry or through the physical mixing of states with different polarization selection rules and unequal transition strengths.

\end{document}